# Hierarchical Assembly of Chiral Porous Molecular Superlattices through Coordination-Modulated Steric Interactions

*Liya Bi[1, 2‡], Zhiyuan Yin[1‡], Hao Zhou[1], Yueqing Shi[1], Zihao Wang[2], Eric S. Yang[1], Wan-Lu Li[3], Joshua S. Figueroa[1, 2]*, Shaowei Li[1, 2, 4]**

[1] Department of Chemistry, University of California, San Diego, La Jolla, CA 92093-0358, USA

[2] Program in Materials Science and Engineering, University of California, San Diego, La Jolla, CA 92093-0418, USA

[3] Aiiso Yufeng Li Family Department of Chemical and Nano Engineering, University of California, San Diego, La Jolla, CA 92093-0448, USA

[4] Department of Physics, University of California, San Diego, La Jolla, CA 92093-0112, USA

[‡]These authors contributed equally to this work.

*Corresponding Authors: shaoweili@ucsd.edu (S.L.); jsfig@ucsd.edu (J.S.F.)

# ABSTRACT

Constructing porous molecular superlattices with large pores and long periodicities typically requires synthetically elongated backbones or metal adatoms that directly bridge molecules. Here, we demonstrate a distinct mechanism in which local coordination indirectly regulates intermolecular steric interactions, enabling a compact *m*-terphenyl isocyanide ($CNAr^{Mes2}$) on Ag(111) to assemble hierarchically into chiral porous superlattices with ~5 nm hexagonal pores and a ~9 nm lattice period, nearly an order of magnitude larger than the precursor itself. Combining structural and vibrational characterization with theoretical modeling, we identify a chiral trimer as the primary building block. Rather than directly linking adjacent molecules, a single Ag adatom coordinates exclusively to the central ligand, elevating it above its two terrace-bound neighbors. This vertical offset relieves steric crowding between the bulky mesityl substituents and enables stabilizing bilateral C–H···π and dispersion interactions, while collective molecular tilting breaks mirror symmetry. Chirality propagates across multiple length scales: trimers first assemble into discrete rings and ribbons, and at higher coverage, 14-molecule ribbon segments serve as extended supramolecular linkers connecting at chiral threefold junctions to generate two enantiomeric superlattices with 54 molecules per primitive unit cell. Scanning tunneling spectroscopy further reveals size-dependent quantum confinement of Ag(111) surface-state electrons within the rings and hexagonal pores. These findings establish coordination-modulated steric control as a versatile route to construct mesoscale chiral porous architectures from compact molecular precursors.

Porous molecular superlattices provide a bottom-up route for patterning matter and electronic states at surfaces.[1-3] Pore geometry and chemistry define the local environment, while the lattice period sets the spacing between equivalent sites. Such networks can organize molecular guests[4, 5] and template the growth of metal nanoclusters.[6, 7] On coinage metals, molecular pores confine surface-state electrons, creating arrays of quantum corrals.[8, 9] Coupling between neighboring cavities can generate dispersive bands[10] or, for particular lattice geometries, isolated flat bands.[11] The molecular framework itself can also support electronic bands with tunable dispersion.[12-14]

Established strategies for constructing porous molecular superlattices exploit directional hydrogen bonding,[15, 16] metal-ligand coordination,[17, 18] and on-surface covalent coupling.[19, 20] In many of these networks, the positions of the binding or reactive groups on each molecule constrain the geometry of the pore edges. Increasing the separation between these groups by extending the molecular backbone thus provides a common route to larger pores and longer lattice periods.[17, 21, 22] An attractive alternative is through the collective organization of compact molecular precursors. Arranging multiple molecules along individual pore edges can enlarge pore openings,[16] while expanding densely packed molecular domains between adjacent pores can substantially increase the lattice periodicity.[23] Hierarchical assembly offers a means of influencing both dimensions through the geometry and packing of supramolecular building blocks.[24, 25] Nevertheless, examples of compact molecules assembling hierarchically into porous superlattices with both large openings and long lattice periods remain scarce. Here, we report that the hierarchical assembly of $CNAr^{Mes2}$ (**Figure 1**) on Ag(111) generates chiral porous superlattices with pore openings nearly four times the molecular length and a lattice period exceeding six times that length.

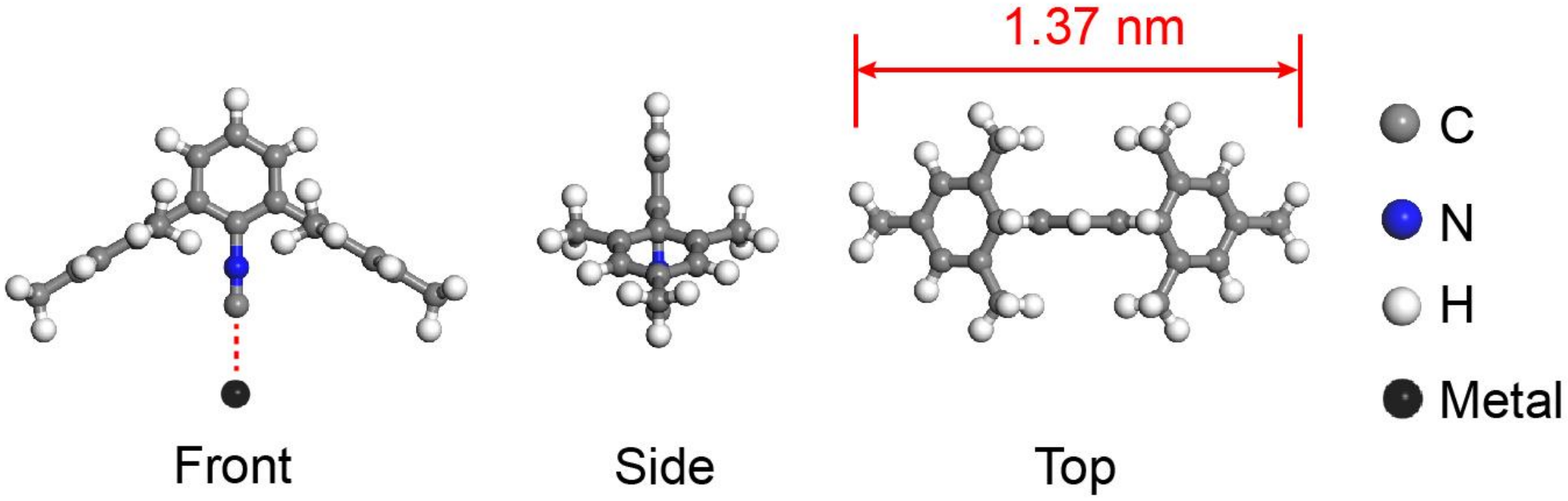

**Figure 1. Molecular Structure of $CNAr^{Mes2}$ ($Ar^{Mes2}$ = $2,6\text{-}(2,4,6\text{-}Me_3C_6H_2)_2C_6H_3$).** The red dashed line denotes coordination to metal surfaces through the terminal isocyanide carbon.

In $CNAr^{Mes2}$, two mesityl groups flank the isocyanide substituent on the central aryl ring (**Figure 1**).[26, 27] The ligand binds end-on to metal surfaces through the terminal isocyanide carbon, exposing the outer faces of the flanking groups to adjacent ligands. The mesityl groups restrict how closely other ligands can approach, yet their extended contact surfaces can also provide substantial stabilization through London dispersion.[28-30] The balance between steric repulsion and intermolecular attraction therefore depends sensitively on the relative positions and orientations of the interacting groups. We previously showed that the adsorption geometry of $CNAr^{Mes2}$ is sensitive to the local coordination environment of the surface metal atoms.[31-33] Vibrational spectroscopy on Au(111) also revealed a redistribution of steric pressure within the ligand upon intermolecular association.[31]

On Ag(111), scanning tunneling microscopy (STM) images reveal predominantly one-dimensional ribbons accompanied by isolated rings at low $CNAr^{Mes2}$ coverage (**Figure 2a**). Despite their different morphologies, both assemblies exhibit a repeating sequence of three protrusions, with the central protrusion appearing higher than its two neighbors (**Figures 2b-e** and **S2**). We assign this recurring three-protrusion motif to a molecular trimer, the primary supramolecular building block of both assemblies. The three ligands tilt in the same direction within each trimer. The two mirror-related configurations are designated left-tilted (**Figure 2b, c**) and right-tilted (**Figure 2d, e**).

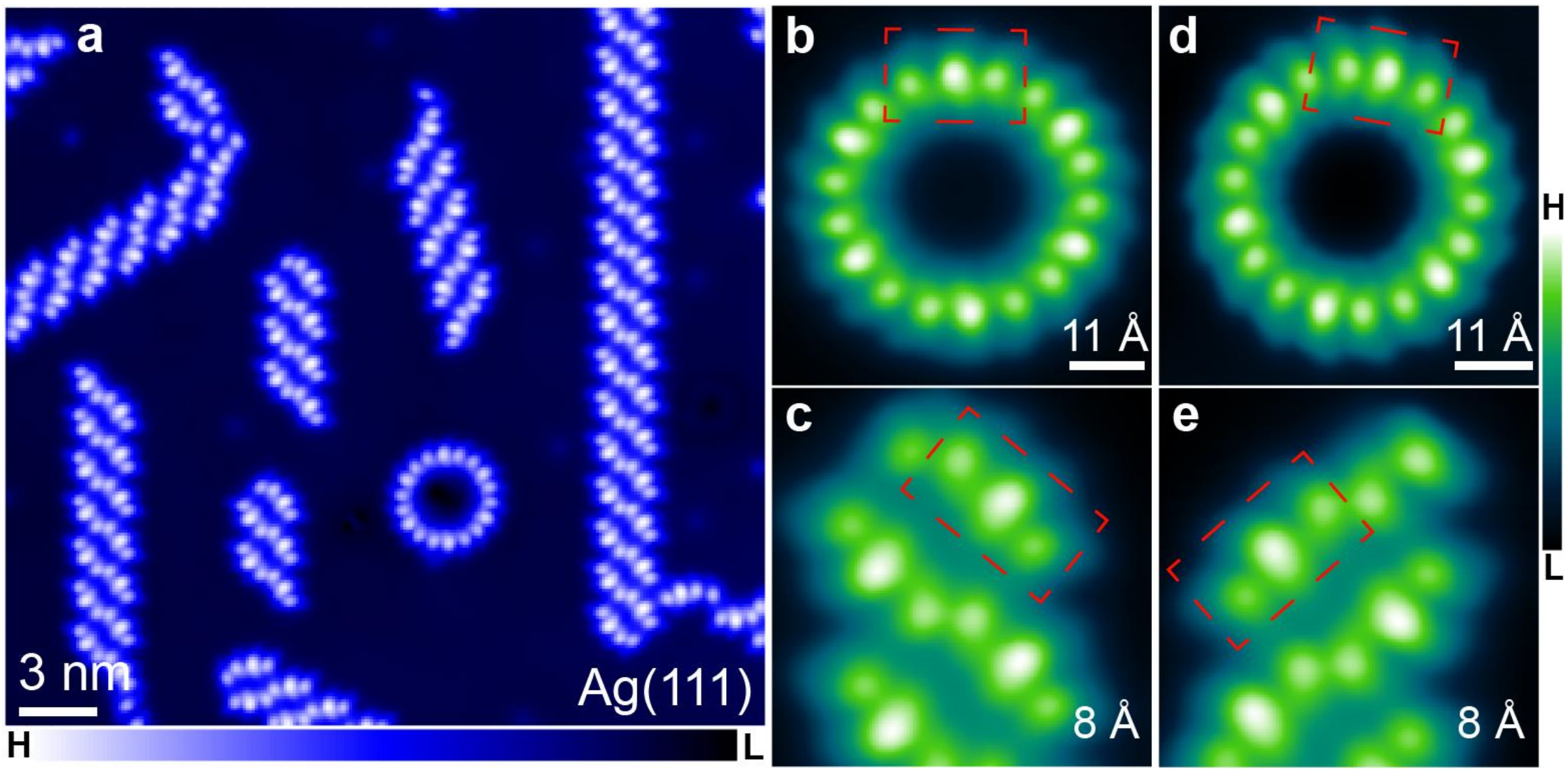

**Figure 2. Chiral rings and ribbons on Ag(111).** (**a**) STM overview at low coverage. (**b-e**) Rings (b, d) and ribbons (c, e) composed of left-tilted (b, c) or right-tilted (d, e) trimers. Each red dashed rectangle outlines one trimer.

Each ring or ribbon comprises trimers of a single handedness. Such propagation of chirality has also been observed in other surface-confined molecular systems.[34, 35] In a ring, six trimers associate head-to-tail, enclosing an exposed region of Ag(111) within 18 molecules (**Figure 2b, d**). In a ribbon, neighboring trimers associate through two distinct interfaces (**Figure 2c, e**). Two trimers related by a twofold rotation from a staggered contact involving one ligand from each trimer (**Figure S3**), defining the ribbon width. Additional contacts between neighboring trimers along the ribbon axis allow ribbons of varying lengths to grow.

As coverage increases, ribbon segments meet at threefold junctions to form a network of hexagonal pores (**Figure 3a**). In ordered domains, opposite edges of each pore lie ~5 nm apart, and the periodicity is ~9 nm (**Figure 3a-c**). Each pore edge consists of a 14-molecule ribbon segment comprising four trimers and two additional molecules (**Figure 3d**). The same arrangement is also observed in isolated ribbon segments at low coverage (**Figure 3e**), suggesting that these segments serve as secondary supramolecular building blocks for the porous network. At each junction, six molecules form a chiral three-armed pinwheel linking three ribbon segments (**Figure 3f**). The resulting hexagonal superlattice thus accommodates 54 $CNAr^{Mes2}$ molecules per primitive unit cell. Within each superlattice domain, the trimers constituting the ribbon segments share the same handedness. Chirality thus propagates through successive levels of hierarchical assembly, giving rise to two enantiomeric porous superlattices (**Figure 3b, c**).

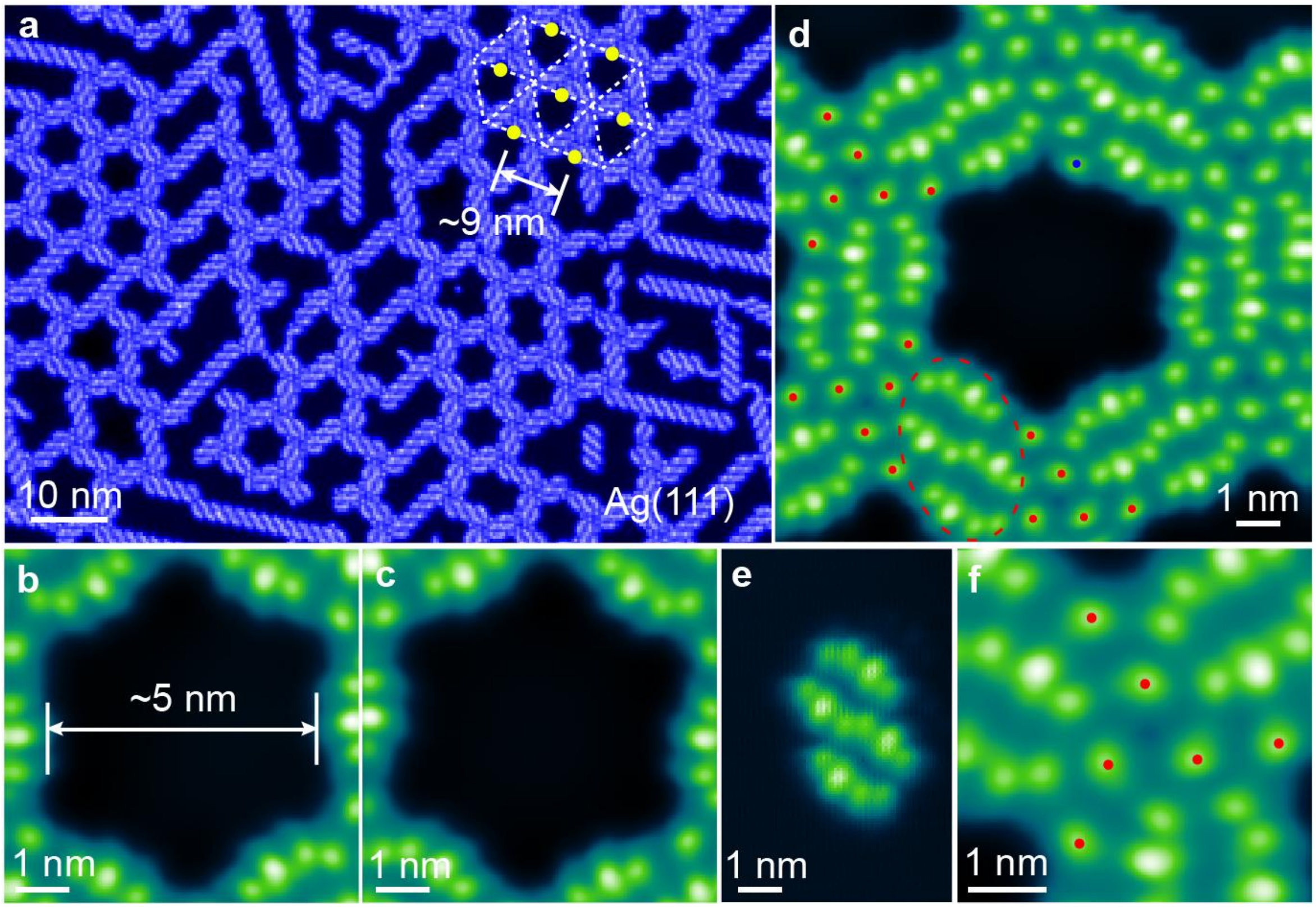

**Figure 3. Chiral porous superlattices on Ag(111).** (**a**) STM overview at higher coverage. Yellow dots mark unit cell centers and white dashed lines trace the lattice. (**b, c**) Hexagonal pores bounded by right-tilted (b) or left-tilted (c) trimers. (**d**) Molecular packing around a hexagonal pore. The dashed ellipse outlines a 14-molecule left-tilted ribbon segment. The red dots mark junction molecules, and the blue dot indicates a $CNAr^{Mes2}$ defect. (**e**) An isolated 14-molecule segment at low coverage. (**f**) Highlighted six molecules (red dots) at a threefold junction.

Although $CNAr^{Mes2}$ ribbons exhibit a range of lengths (**Figure 2a**), both enantiomeric superlattices consistently feature 14-moleculee ribbon segments along their pore edges. What determines this characteristic pore size? For anthraquinone on Cu(111), Pawin *et al.* attributed the formation of a honeycomb network with ~5 nm pores to a balance between short-range attraction and long-range substrate-mediated repulsion.[16] Wyrick *et al.* subsequently proposed that confinement of surface-state electrons favors a particular pore size.[36] Our observations suggest an additional geometric constraint arising from hierarchical assembly. The 14-molecule ribbons segments function as extended supramolecular linkers whose dimensions and connectivity at threefold junctions help define the pore size and lattice periodicity. Hierarchical assembly thus enables compact molecular precursors to collectively fulfill the structural role of much larger molecular scaffolds.

Near monolayer coverage, densely packed domains coexist with the porous superlattice (**Figure S4**). The loss of distinct trimer contrast in these domains suggests that denser packing competes with the contacts that favor the open structure.[37, 38]

The recurrence of chiral trimers in rings, ribbons, and porous superlattices raises the question of what governs their formation. Given the mirror relationship between the two trimer configurations, we selected the left-tilted trimer for spectroscopy and structural modeling. STM-based inelastic electron tunneling spectroscopy (STM-IETS)[33, 39] at the three ligand positions in both a ring and a ribbon reveals two isocyanide stretching features near 262 and 267 meV (**Figure 4a, b**). The appearance of both features at individual molecular positions contrasts with the single stretching feature observed for an isolated $CNAr^{Mes2}$ ligand.[33] This observation suggests that inelastic excitation extends beyond the ligand directly beneath the STM tip, possibly through spatially extended electronic states mediating inelastic tunneling,[40] intermolecular vibrational coupling,[41, 42] or both.

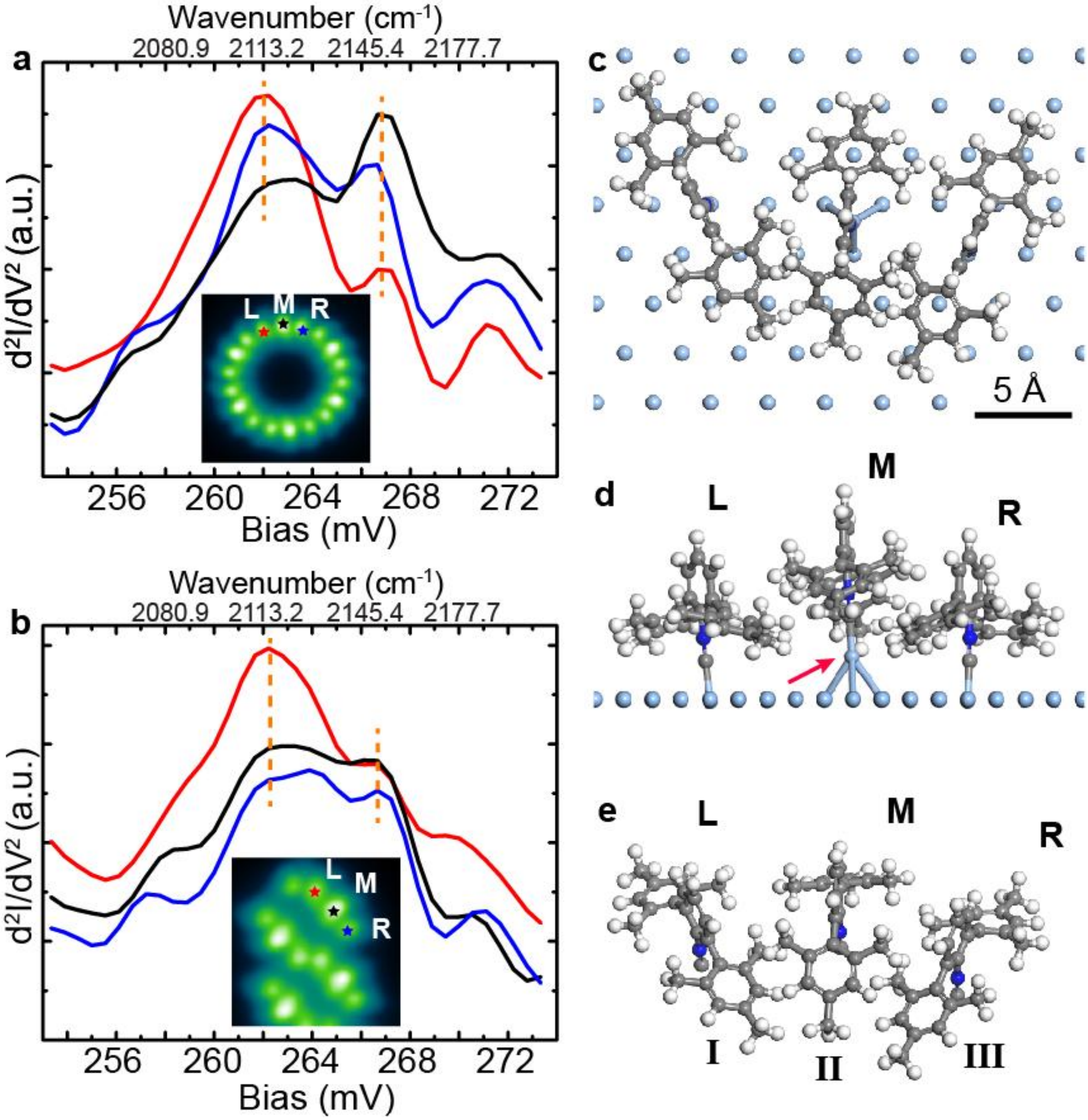

**Figure 4. Site-resolved vibrational spectra and proposed coordination geometry of a left-tilted $CNAr^{Mes2}$ trimer.** (**a, b**) STM-IETS spectra of a trimer in a ring (a) and a ribbon (b). Stars mark the measurement sites on the left (L), middle (M), and right (R) ligands in a trimer. Orange dashed lines indicate the two isocyanide stretching features. (**c-e**) Top (c), side (d), and oblique (e) views of the DFT-relaxed trimer. The arrow in (d) identifies the Ag adatom. The substrate is omitted in (e) to highlight rings I-III involved in the proposed C-H···π contacts.

Moreover, the spectra retain a pronounced spatial dependence, particularly in the ring. The 267 meV feature is more intense than the 262 meV one over the middle ligand, whereas the relative intensities reversed over the two outer ligands, suggesting that each feature arises predominantly from the corresponding ligand(s). The similar STM contrast of the outer ligands (**Figure 2b-e)** suggests comparable coordination environments, which may explain why their stretching modes remain unresolved within the broader 262 meV feature. The less pronounced spatial dependence in the ribbon likely arises from additional intertrimer contacts that modify intermolecular coupling.

The isocyanide stretching frequency is highly sensitive to the ligand coordination mode, with enhanced π-back-bonding at bridge or hollow sites expected to induce a pronounced red shift.[33] Since both features in the spectra lie close or above the stretching energy of unbound $CNAr^{Mes2}$ in solution,[26] atop coordination of all three ligands are expected. Importantly, the close agreement between the 267 meV feature and that of an isolated adatom-bound ligand (~266 meV) further supports the assignment of the central ligand to an Ag adatom.

Based on these spectroscopic assignments and the relative apparent heights of the three ligands in STM, we constructed a model of the left-titled trimer in which the central ligand binds atop an Ag adatom and the two outer ligands bind atop individual terrace atoms. The measured intermolecular separations and trimer orientation relative to the Ag(111) lattice further constrained the initial geometry. All three ligand retain atop coordination upon density functional theory (DFT) relaxation (**Figure 4c, d**). The Ag adatom elevates the central ligand relative to its two neighbors, consistent with its greater height in STM.

Previously, we showed that adatom coordination alleviates steric repulsion between the flanking mesityl groups and the underlying Ag(111) surface.[32] In the trimer, the resulting vertical displacement also relieves steric crowding between neighboring ligands. All three ligands undergo conformational adjustments to accommodate the bulky mesityl groups (**Figure 4d**). Simultaneously, aromatic C-H groups on ring II of the middle ligand approach the $\pi$ faces of rings I and III on the outer ligands (**Figure 4e**), favoring C-H$\cdots\pi$ contacts[43, 44] on both sides. Long-range dispersion interactions across the extended aromatic frameworks are expected to provide addition stabilization.[28-30] The calculated direct intermolecular interaction energy of -69 meV indicates a net attraction among the three ligands. Their collective lateral tilt breaks the in-plane mirror symmetry of the trimer. Given the mirror relationship observed in STM, the right-tilted trimer is anticipated to adopt an analogous coordination geometry with the opposite sense of molecular tilt.

Surface adatoms have been widely exploited as coordination centers linking neighboring molecules into extended assemblies.[17, 18] In the $CNAr^{Mes2}$ trimer, the Ag adatom coordinates exclusively to the central ligand. By elevating the bulky *m*-terphenyl framework of this ligand, the adatom indirectly regulates intermolecular interactions beyond its immediate coordination sphere.

The distinct dimensions and molecular boundaries of the rings and hexagonal pores provide an opportunity to examine how hierarchical assembly influences the confinement of Ag(111) surface-state electrons. Scanning tunneling spectroscopy reveals three resonances in each cavity (**Figure 5a, c**). The corresponding differential conductance maps exhibit a central maximum for the first resonance, an annular distribution for the second, and a weaker central maximum surrounded by enhanced peripheral intensity for the third (**Figure 5b, d**).

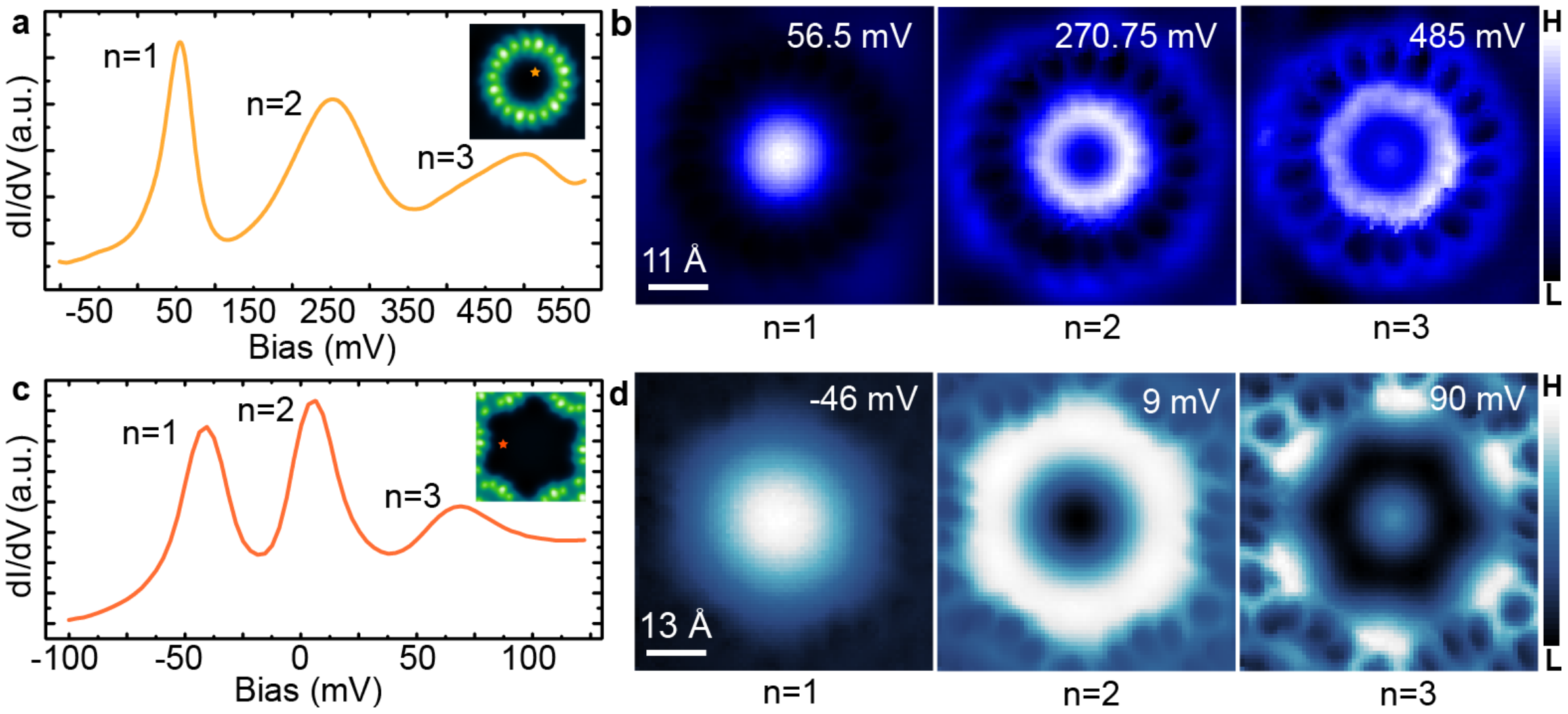

**Figure 5. Geometry-dependent confinement of Ag(111) surface-state electrons.** (**a, c**) Differential conductance spectra acquired inside a right-tilted ring (a) and a left-tilted hexagonal pore (c). Stars mark the measurement positions. (**b, d**) Differential conductance maps of the first three resonances in the ring (b) and the hexagonal pore (d) at the indicated biases.

All three resonances occur at higher energies in the smaller ring. The energy interval between the first and third resonances increases from ~0.11 eV in the hexagonal pore to ~0.45 eV in the ring, consistent with stronger spatial quantization in the smaller cavity.[45] The ring resonances also appear broader, suggesting shorter lifetimes possibly due to enhanced scattering losses associated with its smaller dimensions and narrower molecular boundary.[46-48]

In summary, the hierarchical assembly of $CNAr^{Mes2}$ on Ag(111) illustrates how local coordination can influence molecular organization across multiple length scales. Our results support a model in which coordination to a single Ag adatom modulates intermolecular steric constraints, enabling the formation of a chiral trimer. The subsequent association of these trimers into 14-molecule ribbon segments establishes a second level of structural organization, allowing compact molecular precursors to collectively fulfill the role of extended molecular linkers. This hierarchy gives rise to chiral porous superlattices with both large pore openings and long lattice periods. Systematic modification of the flanking substituents could provide a means of tuning the balance between steric repulsion and intermolecular attraction, thereby influencing the geometry and packing of the resulting supramolecular building blocks. Functionalizing the end-on-bound framework could also position electronically active groups farther from the metal surfaces,[49, 50] potentially reducing substrate coupling and enabling porous superlattices with tailored electronic properties.

## ACKNOWLEDGMENT

This work was primarily supported by National Science Foundation (NSF) under Grants CHE-2539861 (to S.L.) and DMR-2614051 (to S.L. and J.S.F. through UC San Diego MRSEC). This work also used the Expanse supercomputer at the San Diego Supercomputing Center through allocation CSD799 from the Advanced Cyberinfrastructure Coordination Ecosystem: Services & Support (ACCESS) program, which is supported by NSF grants No. 2138259, No. 2138286, No. 2138307, No. 2137603, and No. 2138296.